# TACTIC: Routing Collective Intelligence for Evidence-Efficient Transportation Planning

**Muhammad Shajid Shahriar**
Institute of Transportation Studies
University of California, Berkeley
Berkeley, CA 94720
Email: msshahriar@berkeley.edu

## ABSTRACT

Fragmented public discourse presents an information-routing problem: individual contributions may describe experiences, causes, remedies or supporting evidence, yet engagement volume alone does not reveal how these contributions connect or when additional information becomes redundant. This study introduces TACTIC (Topological Analysis of Collective Transportation Intelligence for Cost-Efficient Planning), a tiki-taka-inspired multilayer information-network framework for evidence-efficient transportation planning. Using three months of Road Planners Bangladesh discourse, the study analyzes 2,071 evidence units across 492 threads through semantic flow motifs, decision-state reachability, topological diagnostics, entropy-weighted prioritization and nested evidence packages. Problem-Solution-Implementation and Cause-Solution-Implementation sequences showed positive deviations under 500 thread-length-preserving permutations, but none of the six tested patterns remained significant after Holm adjustment. Under the fixed six-step network specification, 234 threads (47.6%) satisfied the modeled decision-sink reachability criterion. Structural rankings agreed more closely with evidence-unit frequency (Kendall's tau = 0.905) than with thread frequency (tau = 0.524). Human-authored posts and comments preserved all three leading topics and maintained high agreement with the full ranking (tau = 0.905), while avoiding 9.4% of modeled analytical burden. TACTIC supports information-network analysis and evidence triage rather than causal inference, population-level estimation or automatic project selection. The findings motivate more targeted preliminary investigation without establishing monetary savings or externally validated decision accuracy.

## 1. Introduction

Fragmented online discourse presents a computational information-routing problem. Partial observations, causal explanations, proposed remedies and supporting evidence are distributed across discussion threads, locations and information modalities. Conventional frequency-based summaries reveal what is discussed but provide limited information about how complementary contributions connect to decision-relevant states or when additional information ceases to change analytical priorities. Transportation planning provides a practical setting for investigating this problem because public agencies must allocate limited analytical resources across numerous competing reports, operational concerns and infrastructure needs.

Transportation agencies must decide which reports warrant investigation before committing staff time to surveys, public meetings, field observations and consultant studies. These activities are essential for representative measurement and engineering validation, but applying them early to numerous unverified concerns can impose search and coordination burdens. The challenge matters in both the United States, where major transportation investments entail formal financial and management oversight, and Bangladesh, where the World Bank reported in 2018 that average driving speed in Dhaka was about 7 km/h and estimated that congestion consumed 3.2 million working hours per day (Bird et al. 2018). These figures establish context, not savings attributable to TACTIC.

Transportation users observe geographically dispersed service failures, infrastructure defects and operating conditions during routine trips. Crowdsourcing can supplement conventional data collection, but data quality, management and verification remain important (Misra et al. 2014; Grant-Muller et al. 2015). Network-based transportation research has demonstrated how connectivity-aware analytical approaches can inform infrastructure planning and intervention design (Olmos et al. 2020). The potential advantage is better targeting of formal investigation, not its elimination.

Using service-request data from 100 cities, Schiff (2025) found that collaborative citizen input was associated with improved service-request resolution. The U.S. Department of Transportation reported that the Kentucky Transportation Cabinet saved $750,000 annually after discontinuing its legacy telephone-based 511 service and partnering with Waze (U.S. Department of Transportation 2020). Neither result estimates savings from TACTIC. Here, efficiency is assessed in terms of modeled evidence-processing burden and ranking fidelity.

This opportunity creates a second problem. Social-media evidence is dispersed across posts, comments, images, places and time, and high activity does not establish population prevalence or planning importance. Platform access, self-selection, visibility algorithms, duplication and expressive behavior can bias what is observed and who is heard (Olteanu et al. 2019). Crowdsourced reports may also overwhelm agencies when incomplete or repetitive submissions require manual interpretation before they become operationally useful (Misra et al. 2014). Therefore, social-media volume cannot be treated as a vote and public discourse cannot replace surveys, administrative records, engineering analysis or field validation.

More citizen-generated information does not automatically improve a public service. A large citizen-reporting experiment in Kampala found that additional reporting did not improve the target service when the information did not fit institutional decision processes (Buntaine et al. 2021). Research on resident crowdsourcing in New York City and Chicago also identified spatial and socioeconomic disparities in reporting (Liu, Bhandaram, and Garg 2024). Information availability, representativeness and decision usefulness are distinct. TACTIC organizes complementary contributions and identifies evidence gaps for verification, without treating online participation as representative or transferring responsibility away from agencies.

The relevant information-efficiency question is therefore narrower and testable: can an agency use dispersed public signals to reduce the search space for formal investigation, identify which issue-location pathways warrant verification and determine when additional evidence ceases to change a planning-priority decision? Answering this question also requires comparison with simpler alternatives because a complex framework has practical value only when it contributes information beyond frequency, engagement or conventional topic prevalence.

Existing computational approaches address different aspects of fragmented information. Probabilistic topic models, such as latent Dirichlet allocation, characterize the thematic composition of document collections (Blei, Ng, and Jordan 2003). Argument-mining methods identify argumentative components and relationships within textual discourse (Habernal and Gurevych 2017; Stab and Gurevych 2017). Frequency-based approaches provide transparent measures of observed issue prominence. TACTIC integrates complementary capabilities by representing contributions through decision roles, linking them in a multilayer information network, estimating their modeled reachability to downstream decision states and comparing alternative evidence packages under a predefined ranking-fidelity criterion. Its contribution is the integration of these functions rather than a new topic-modeling, argument-mining or graph-theoretic algorithm. LDA and argument-mining algorithms were not evaluated as empirical benchmarks.

The present study addresses this question by examining whether fragmented comments can form a sequential chain from lived experience to problem identification, causal diagnosis, solution development, implementation and supporting evidence. The conceptual analogy is tiki-taka football. A team that repeatedly exchanges the ball without advancing may dominate possession but create little scoring opportunity, while an unsupported long pass may bypass collective structure and depend on a small number of players. Tiki-taka instead progresses through short, coordinated passes in which multiple players contribute local information to a common attack. Flow-motif studies show that this style is not defined by pass count alone; it has recurring sequential structures that distinguish Barcelona's passing profile from other teams (Gyarmati, Kwak, and Rodríguez 2014; Bekkers and Dabadghao 2019). In public planning discourse, a comparable sequence occurs when one contributor reports an experience, another identifies a cause, and another advances a feasible response. The football analogy is therefore operationalized as a motif model rather than used only as a metaphor. It allows progressive sequences and direct Problem–Solution transitions to be compared with randomized discourse sequences. Figure 1 illustrates the contrast. Short passes represent complementary contributions that may form a candidate pathway toward agency verification. The dashed Problem–Solution transition illustrates a potential shortcut, with its observed-to-null comparison reported as exploratory. The illustrated statements are hypothetical examples rather than quotations from the empirical dataset. The passes represent relationships among ideas, not verified interpersonal replies.

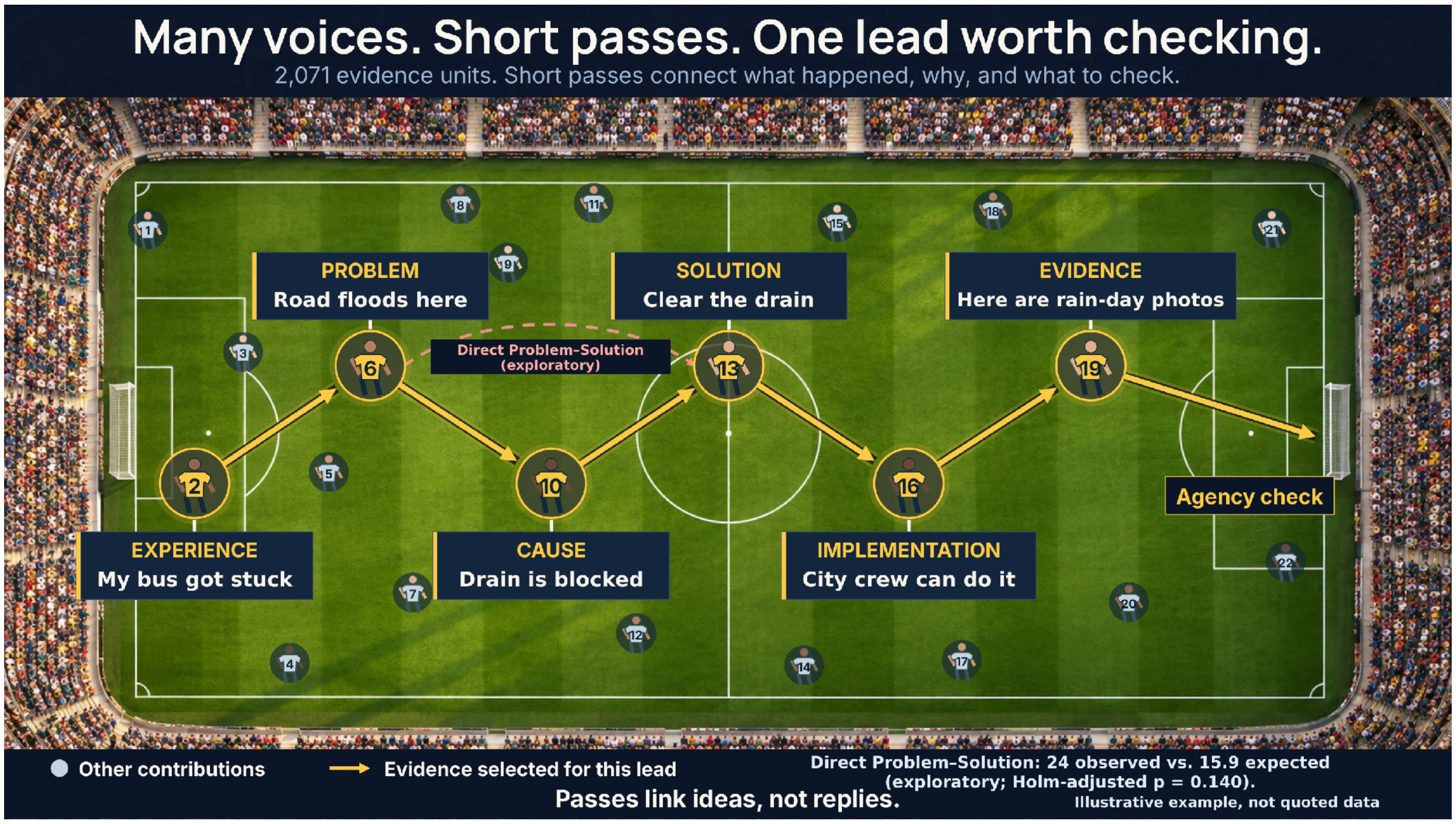

Figure 1: **TACTIC’s tiki-taka evidence-routing mechanism.**

The approach draws on methods for analyzing spatially embedded human behavior networks. Human mobility research has shown that passively observed digital traces can reconstruct regular behavior when spatial and temporal constraints are explicitly modeled rather than assumed away (González et al. 2008; Jiang et al. 2016). More recent work demonstrates that spatial-social network structure can produce materially different long-run adoption forecasts even when models fit the same aggregate history (Wu, Salgado, and González 2025), while DeepTimeGeo reconstructs trajectories from sparse observations through mobility-informed constraints (Cao et al. 2026). Sink

Proximity values a current dispatch opportunity by the future demand and flow states that it can reach under limited foresight (Wang et al. 2026), and multiscale network regularization identifies influential regions while reducing parameter burden (Kasliwal et al. 2025). TACTIC transfers these principles from mobility trajectories and infrastructure networks to discourse: comments are treated as sparse behavioral traces, locations and topics form coupled layers, and each signal is valued partly by the decision states reachable downstream. The transfer remains auditable by separating structural distinctiveness from decision fidelity. Frequency baselines test whether TACTIC adds information beyond simple rankings, while evidence-package comparison determines whether less information preserves the same planning decision.

Two additional methodological components complement the framework. First, multilayer network analysis represents sequential, semantic, spatial and decision relations without collapsing them into one edge type (Kivelä et al. 2014). Second, persistent homology and Mapper test whether apparent issue structures remain visible across similarity scales rather than depending on one arbitrary clustering threshold (Edelsbrunner, Letscher, and Zomorodian 2002; Singh, Mémoli, and Carlsson 2007; Carlsson 2009). Research on social influence and information provision further cautions that visibility and additional information should not automatically be interpreted as independent evidence of planning importance (Walker et al. 2011; Wu, Amin, and Ozdaglar 2021).

Building on these arguments, this study introduces TACTIC, a framework for the Topological Analysis of Collective Transportation Intelligence for Cost-Efficient Planning. Throughout this study, cost efficiency refers to preserving ranking fidelity under modeled evidence-processing burden rather than a measured reduction in monetary expenditure. TACTIC converts public statements into auditable decision-role assignments, represents their sequential, semantic, spatial and downstream relations through a multilayer network and examines whether locally incomplete contributions combine into planning-relevant pathways. Persistent topology evaluates the multiscale structure of the discourse, while evidence-package analysis determines whether auxiliary information changes the topic-priority decision sufficiently to justify its modeled analytical burden. Because actor-level exposure data and observed agency decisions were unavailable, the analysis is interpreted as an auditable decision-support framework rather than a causal behavioral model.

From an information-network perspective, TACTIC identifies candidate decision-relevant pathways in fragmented collective discourse while limiting unnecessary information-processing burden. It integrates semantic progression, multilayer relational structure, decision-state reachability, topological diagnostics and evidence-package selection in a transportation planning application. Topological diagnostics characterize the corpus but are not direct inputs to the structural priority ranking.

The study pursues three objectives:

i. To examine whether progressive decision-role sequences occur more frequently than expected under thread-length-preserving randomization;

ii. To quantify modeled reachability to implementation or evidence states within a multilayer discourse network and characterize its multiscale semantic structure using topological diagnostics; and

iii. To compare structural topic priorities with frequency-based baselines and identify the least burdensome tested evidence package that preserves the leading priorities with high ranking agreement.

## 2. Methods

The empirical demonstration uses the archived Road Planners Bangladesh dataset originally developed for a published study on digital storytelling in transportation planning (Shahriar et al. 2025) and subsequently examined through a published game-theoretic framework for citizen-informed traffic law reform (Shahriar 2026). Whereas these earlier studies investigated public narratives and institutional reform, the present study introduces a distinct computational analysis of semantic progression, multilayer information-network structure, modeled decision-state reachability and evidence-package efficiency.

During a three-month collection period, contributors shared transportation experiences, complaints and suggestions through text, image and video posts. The workbook contained original Bangla text, English translations, post captions, comments and reactions. Generated image captions were available for secondary analysis. Video records contributed posted captions and comments only; no video frames, audio or motion content were analyzed.

The original study reports following a research ethics protocol at the Islamic University of Technology and informing contributors that their narratives could be analyzed for research (Shahriar et al. 2025). This manuscript does not assert a separate institutional determination for the secondary analysis. Usernames, profile identifiers and direct links were excluded from analysis. Results are reported in aggregate, without searchable verbatim participant quotations or public redistribution of the workbook (Fiesler and Proferes 2018).

The analytical inventory distinguishes identifiable threads from usable post-text units. Of 496 posts reported in the earlier study, 492 had identifiable thread records and 484 contributed usable post-text units. The analyzed corpus comprised 484 post texts, 1,227 comments and 360 retained generated image captions (Table 1).

The archived workbook records observed post dates from March 12 to June 26, 2024. Four slots in the visible identifier sequences lack matching post records. Eight identifiable threads lack usable post-caption text in both the original and English columns; five of these have nine comments between them. Overall, 397 threads carry at least one nonblank comment, and 1,162 of 1,227 comments have a nonblank English translation in the workbook. These are source-workbook counts, not a separate reconstruction of English preprocessing.

The caption worksheet supplies 361 populated caption records, one of which has no matching identifiable post. The remaining 360 map to all 280 image threads. Of those threads, 277 have any nonblank human post or comment text in the original or translated workbook fields; three have generated captions but no such human source text. The archive does not document why an earlier source-image inventory contained 362 images.

The observations represent discourse produced by members who used Facebook and chose to participate in the Road Planners Bangladesh initiative. They are not interpreted as a nationally representative sample of transportation users or as estimates of the prevalence of transportation problems in Bangladesh. This distinction follows established cautions concerning platform access, self-selection, visibility, population and processing biases in social-media research (Olteanu et al. 2019).

Table 1. Audited Composition of The Road Planners Bangladesh Analytical Dataset

| Component | Count | Analytical content | Treatment |
| --- | --- | --- | --- |
| Text posts | 37 | Post text and comments | Included |
| Image posts | 280 | Post caption, comments and generated image captions | Included |
| Video-caption posts | 175 | Posted caption and comments only | No video frame or audio analysis |
| Identifiable threads | 492 | 37 + 280 + 175 | Four fewer than the original published post count |
| Usable post-text units | 484 | Post text represented in English for analysis | Eight identifiable threads had no usable post text |
| Comments | 1,227 | Comment evidence units | Ordered by workbook sequence, not reply chronology |
| Generated image captions | 360 | Mapped to identifiable image threads | Auxiliary evidence |

| Component | Count | Analytical content | Treatment |
| --- | --- | --- | --- |
| Human-authored units | 1,711 | 484 post texts + 1,227 comments | D2 |
| Total evidence units | 2,071 | 1,711 human-authored units + 360 captions | D3 |

## 2.1 Evidence-Unit Representation

Each usable post, comment or generated image caption was represented as an evidence unit. The unit was not interpreted as a unique person because contributor names and reply-to relationships were unavailable. Instead, it retained the contextual dimensions needed to reconstruct the discourse:

$$u_i = \left(x_i, p_i, m_i, t_i, l_i, r_i\right) \tag{1}$$

where $u_i$ denotes evidence unit i; $x_i$ is the English text used for analysis; $p_i$ is the parent post identifier; $m_i$ is modality; $t_i$ is within-thread order; $l_i$ is the set of normalized place mentions; and $r_i$ is the assigned decision role. Equation 1 is a study-specific representation that follows the broader principle that sparse digital traces should preserve their temporal, spatial and contextual dimensions rather than be reduced immediately to aggregate counts (Jiang et al. 2016; Cao et al. 2026).

Comments were ordered according to their position in the workbook. In the absence of reply-to metadata, the order represents observed thread sequence and not confirmed interpersonal response. Generated captions were attached to their corresponding image post but were excluded from human interaction sequences.

## 2.2 Semantic Decision Roles

TACTIC represented transportation discourse as movement among ten decision roles: experience, problem, cause, impact, equity or value, constraint, solution, implementation, evidence and other. A transparent lexicon-assisted procedure assigned one dominant role to each evidence unit. For candidate role r, the preliminary role score was

$$S_{ir} = \sum_{q \in Q_r} \alpha_{rq} I\left(q \in x_i\right) \tag{2}$$

where, $S_{ir}$ is the score of evidence unit $i$ to role $r$; $Q_r$ is the prespecified phrase set for role $r$; $\alpha_{rq}$ is the pattern weight assigned to pattern $q$; and $I(\cdot)$ equals one when the pattern is present in $x_i$ and zero otherwise. The role receiving the highest score was assigned. Evidence, causal and implementation patterns received precedence when two roles had equal scores.

The role assignment used lexicon-assisted classification followed by manual review, informed by dictionary-based content analysis (Grimmer and Stewart 2013). The author reviewed assignments against the available English text and corrected evident mismatches before freezing the labels. No independent inter-rater validation is reported. Units not assigned a specific role are retained in the residual category. In ties, the documented classifier gave precedence to evidence, causal and implementation patterns.

## 2.3 Topic, Modality and Spatial Linkage

Human text belonging to the same post was combined into a thread document. Word-level and character-level term frequency-inverse document frequency representations were used to reduce sensitivity to word inflection, translation variation and misspelling (Salton and Buckley 1988). Threads were assigned to seven transportation issue families: (1) Infrastructure development, roads and bridges; (2) urban congestion and traffic management; (3) rail operations, tracks and incidents; (4) road safety, enforcement and driver behavior; (5) metro expansion, fares and service; (6) bus and passenger service, crowding and travel; and (7) pavement materials and climate resilience. The guided similarity of thread $i$ to topic $k$ was:

$$s_{ik} = 0.75cos\left(v_i^w, v_k^w\right) + 0.25cos\left(v_i^c, v_k^c\right) + 0.025h_{ik} \tag{3}$$

where $s_{ik}$ is the guided similarity of thread i to topic family k; $v_i^w$ and $v_i^c$ are the word- and character-level TF-IDF vectors of thread i; $v_k^w$ and $v_k^c$ are the corresponding topic prototypes; $\cos cos\,(\cdot)$ denotes cosine similarity; and $h_{ik}$ is a bounded keyword-support term. The topic with the highest score was assigned and its normalized score was retained as a normalized topic-assignment score, not a calibrated probability.

The coefficients in Equation 3 (0.75, 0.25 and 0.025) are fixed design parameters, not estimated behavioral coefficients. They define the central guided-topic specification; the assignment score is not a calibrated probability. Preliminary NMF model selection explored five through ten components, but it was not a test of ranking stability under alternative topic assignment. The results below use the seven guided topic families.

Place names were extracted from human text through a curated gazetteer of Bangladesh cities, districts, corridors, roads, stations and transportation facilities. Variants were normalized to common names. No location was assigned when the text contained no spatial cue. Forty-two normalized places were identified. This conservative treatment follows spatial-behavioral research showing that network processes should be linked to place without inventing unavailable spatial information (González et al. 2008; Wu, Salgado, and González 2025).

## 2.4 Frequency Baselines

Two simple descriptive baselines were retained to determine whether the structural ranking merely reproduced corpus size. The evidence-unit-frequency baseline ranked topics by their total numbers of posts, comments and generated captions. The thread-frequency baseline ranked topics by the number of unique parent posts assigned to each topic. Each baseline was compared with the full TACTIC topic order through Kendall rank correlation and top-three overlap (Kendall 1938). These baselines do not constitute external ground truth. They establish how much the structural priority differs from transparent count-based alternatives.

## 2.5 Multilayer Spatial-Behavioral Network

TACTIC constructed a directed multilayer graph rather than collapsing all relationships into one adjacency structure. Multilayer networks preserve distinct relational mechanisms and allow the same evidence unit to participate in several layers (Kivelä et al. 2014):

$$G = \left\{G_{seq}, G_{sem}, G_{sp}, G_{dec}\right\} \tag{4}$$

where $G_{seq}$ contains chronological within-thread edges; $G_{sem}$ contains same-topic semantic-neighbor edges; $G_{sp}$ records shared normalized place relationships; and $G_{dec}$ contains links associated with semantic progression and decision sinks.

Sequential edges linked adjacent evidence units within each thread. The central specification assigned reliability 0.92 to forward semantic movement, 0.80 to lateral movement and 0.66 to backward movement. Generated-caption edges were discounted by 55% because they represented machine descriptions rather than expressed judgments. Semantic edges linked up to nine same-topic non-self neighbors with cosine similarity of at least 0.30 and nondecreasing decision-role rank. These fixed values define the central analytical network and are not interpreted as empirically estimated probabilities of causal transmission or behavioral influence.

The network contained no user-to-user social edges because participant identities and reply-to relationships were unavailable. Therefore, the structure measures how claims may support one another and not who influenced whom. This distinction is important because apparent social influence can be biased when peer exposure and shared unobserved preferences cannot be separated (Walker et al. 2011).

Some network connections are explicitly constructed using decision-role progression rules. Motif analysis characterizes the ordering of role labels in the observed discourse, whereas network reachability can reflect modeled links introduced by the construction rules. Neither verifies interpersonal reply paths or causal influence.

## 2.6 Tiki-Taka Flow Motifs and Exploratory Permutation Inference

The tiki-taka analogy was operationalized through recurring semantic-role sequences. Network motifs identify recurring local structures that distinguish system organization, while football flow motifs characterize coordinated passing behavior rather than pass volume alone (Milo et al. 2002; Gyarmati, Kwak, and Rodríguez 2014; Bekkers and Dabadghao 2019). The corresponding transportation sequences examined whether locally incomplete statements advanced a discussion toward a more decision-ready state.

Five progressive triples were prespecified: (1) Experience–Problem–Solution; (2) Problem–Cause–Solution; (3) Cause–Solution–Implementation; (4) Problem–Solution–Implementation; and (5) Solution–Implementation–Evidence.

A direct Problem–Solution adjacency was recorded as a long-ball transition because it bypassed an explicit causal state. Such a transition was not automatically considered invalid. It could represent an unsupported remedy or an efficient expert shortcut. The observed count $N_m$ for motif $m$ was compared with 500 global-composition, thread-length-preserving role permutations generated using random seed 42. The standardized deviation was:

$$z_m = \frac{N_m - \mu_m^0}{\sigma_m^0} \tag{5}$$

Here $O_{□}$ is the observed motif count, and $\mu_{□}$ and $\sigma_{□}$ are its null mean and standard deviation. For permutation b, $O_{□}^{(b)}$ is its randomized count. The one-sided empirical probability of a count at least as large as observed is:

$$p_{□} = [1 + \sum^{b} I(O_{□}^{(b)} \geq O_{□})] / (B + 1) \tag{5a}$$

The sum is over all $B = 500$ permutations. The correction avoids reporting a zero Monte Carlo p-value (Phipson and Smyth 2010). Holm adjustment covers all six tested patterns, comprising five triples and one two-role transition (Holm 1979).

Motif inference is exploratory. With $B = 500$ permutations, the approximate Monte Carlo standard error at $p = 0.010$ is 0.00445. The empirical p-value uses an add-one correction. Standardized deviations are undefined when the null variance is zero.

The seed-42 reproduction counts contiguous, overlapping sequences within each thread using ordered human-authored units only. Generated captions are excluded. Residual labels stay in sequence and do not serve as target roles. Each null draw shuffles the global human role array and reassigns it to the original thread lengths, preserving overall role counts. The null standard deviation is the sample SD, and a zero SD leaves the z-score undefined.

## 2.7 Decision-Sink Potential

Local motifs identify short semantic sequences but do not show whether a unit has a plausible downstream route to an implementable endpoint. TACTIC adapted the future-aware logic of Sink Proximity, which values a present network position partly through the future opportunities reachable from that position under limited information (Wang et al. 2026). Decision sinks $S$ were units classified as implementation or evidence. For horizon $h$, recursive Decision-Sink Potential was:

$$DSP_i^{(h)} = max\left\{ I(i \in S), \quad \max_{(i,j) \in E} \left[ w_{ij} DSP_j^{(h-1)} \right] \right\}$$

(6)

where $DSP_i^{(h)}$ is the maximum reliability-weighted reachability from unit $i$ to a decision sink within $h$ steps; $E$ is the directed edge set; $w_{ij}$ is the assigned reliability of edge $(i, j)$; and $I(i \in S)$ equals one when unit $i$ is already a sink.

$$DSP_i^{(0)} = I(i \in \mathcal{S}) \quad \text{(6a)}$$

Here $\mathcal{S}$ is the set of evidence and implementation units used as decision sinks.

The central specification used a six-step horizon. A thread was classified as reachable when its maximum unit-level DSP was at least 0.15. The maximum operator represents the strongest available path rather than the sum of all possible paths and therefore prevents dense discussions from receiving an automatic advantage only because they contain more edges. The horizon and cutoff were fixed proof-of-concept parameters and not externally estimated decision thresholds.

## 2.8 Topological Diagnostics and Mapper

Topic and network structures can depend on the similarity scale selected by the analyst. Topological data analysis was used to examine semantic organization across multiple scales. Post-level TF-IDF vectors formed separate point clouds for text, image and video-caption modalities, with cosine distance as the dissimilarity measure. For point cloud $X$ and distance threshold $\varepsilon$, the Vietoris–Rips complex was

$$VR_{\varepsilon}(X) = \left\{ \sigma \subseteq X : d\left(x_a, x_b\right) \leq \varepsilon \ for\ all\ x_a, x_b \in \sigma \right\} \quad \text{(7)}$$

where $\sigma$ is a simplex, $d(x_a, x_b)$ is cosine distance and $\varepsilon$ is the filtration threshold. As $\varepsilon$ increased, zero-dimensional homology $H_0$ recorded the merger of initially disconnected semantic components. Persistent homology distinguishes features surviving across several scales from short-lived structures tied to one threshold (Edelsbrunner, Letscher, and Zomorodian 2002; Carlsson 2009). The distribution of finite component lifetimes was summarized using persistence entropy:

$$H_{pers} = -\sum_{b=1}^{B_H} p_b \ln(p_b), \qquad p_b = \frac{l_b}{\sum_{c=1}^{B_H} l_c} \tag{8}$$

where $l_c$ is the lifetime of persistence bar $c$; $B_H$ is the number of finite bars; $p_b$ is its normalized lifetime; and $H_{pers}$ is persistence entropy (Chintakunta et al. 2015). Larger entropy represents a more distributed lifetime spectrum and is not interpreted as inherently higher-quality discourse. To permit comparison across modality point clouds of different sizes, persistence entropy was normalized by its maximum attainable value, $H_{norm} = \frac{H_{pers}}{\ln(B_H)}$.

Mapper supplied a complementary graph summary using two truncated singular-value-decomposition lens dimensions, a $5 \times 5$ overlapping cover with 35% overlap and DBSCAN within each bin ($\varepsilon = 0.55$; minimum samples = 2) (Singh, Mémoli, and Carlsson 2007; Ester et al. 1996). These parameters were used descriptively and not as externally calibrated clustering settings.

The archived workflow describes H0 lifetimes using a minimum spanning tree of cosine distances. In the Mapper summary, overlapping clusters are linked by shared observations. For the three modality sizes, the unrounded normalized H0 entropy values were 0.99914, 0.99746 and 0.99852 under normalization by $\ln(n - 1)$; the video-caption estimate rounds to 0.999.

## 2.9 Cross-Modal Lexical Comparison

For eligible image threads, the human-authored post caption and comments were compared with the generated image-caption text using TF-IDF cosine similarity. This is a lexical-overlap measure, not a test of semantic equivalence or decision relevance.

## 2.10 Entropy-Weighted Structural Priority

Six topic-level indicators were assembled: (1) risk signal, (2) decision maturation, (3) evidence density, (4) forward progression, (5) sink maturity and (6) spatial breadth. Each indicator was min-max normalized across the seven topics. Entropy weighting assigns greater weight to indicators showing more differentiation in the normalized data; it does not remove design choices about indicators, normalization or aggregation. For indicator $j$,

$$e_j = -\frac{1}{lnK} \sum_{k=1}^{K} p_{kj} lnp_{kj}, \qquad w_j = \frac{1-e_j}{\sum_{q=1}^{J} (1-e_q)} \tag{9}$$

where $K = 7$ is the number of topics; $p_{kj}$ is topic $k$’s normalized share on indicator $j$; $e_j$ is the indicator entropy; and $w_j$ is the resulting nonnegative weight. Indicators with greater cross-topic discrimination receive larger weights (Shannon 1948; Hwang and Yoon 1981). The structural planning-attention priority for topic $k$ was

For each indicator the min–max normalized values are divided by their column sum to form shares. The convention is $0 \ln(0) = 0$. A constant column contributes zero diversification in the reproduced ranking. The weights are nonnegative and sum to one when total diversification is positive.

$$P_k = \sum_{j=1}^{J} w_j z_{kj} \tag{10}$$

where $P_k$ is the composite structural priority and $z_{kj}$ is topic $k$’s normalized value on indicator $j$. $P_k$ is interpreted as an evidence-triage and planning-attention measure. It is not a benefit-cost ratio, safety warrant, capital-program score or funding recommendation.

## 2.11 Evidence Packages and Value of Information

Four nested evidence packages were compared: D0, usable post texts only; D1, those texts and the first eligible comment per represented thread; D2, all human-authored post texts and comments; and D3, D2 plus generated image captions. Let $D_{□}$ denote one tested package and $n_{□}$, $n_c$ and $n_a$ its numbers of post texts, comments and generated image captions, respectively. Unnormalized analytical burden assigns assumed processing weights to those unit counts:

$$C(D_{□}) = n_{□}(D_{□}) + 0.60\, n_c(D_{□}) + 0.35\, n_a(D_{□}) \tag{11a}$$

Normalized burden is $C(D_{□}) / C(D3)$. Fidelity is defined relative to the full modeled D3 ranking, not an external measure of priority or correctness.

$$D^* = arg\,min \{ C(D_{□}) : D_{□} \in \mathcal{D} \text{ and } D_{□} \text{ satisfies both fidelity constraints} \} \tag{11b}$$

In Equation 11b, $\mathcal{D}$ = {D0, D1, D2, D3}. A qualifying package must have Kendall agreement $\tau(D_{□}, D3) \geq 0.90$ and must recover all three topics in the D3 top-three set. Each package uses its own archived six-indicator matrix; min–max normalization and entropy weights are recomputed across its seven topics, assigning zero diversification to a constant indicator. The minimization is restricted to the four tested packages; it does not search over every evidence subset.

The assumed burden covers a restricted component of agency investigation, which can also include discovery, acquisition, independent verification and formal engineering or policy analysis. TACTIC could inform how those resources are allocated, but this experiment does not estimate the expenditures. The formulation is motivated by value-of-information principles (Howard 1966; Wu, Amin, and Ozdaglar 2021), not a monetary or expected-utility valuation.

## 2.12 Workflow and Analytical Outputs

Table 2 consolidates the analytical stages, principal parameters, equations and outputs. Figure 2 presents the complete workflow from distributed public signals to evidence-efficient agency triage. The left column shows the audit, evidence-unit construction, semantic-role assignment and multilayer-network formation. The right column operationalizes the tiki-taka mechanism by tracing locally incomplete contributions from experience through problem, cause, solution and implementation toward evidence.

Table 2. Analytical Stages, Parameterization and Outputs

| Stage | Method and principal parameters | Equations | Primary output |
| --- | --- | --- | --- |
| Audit and evidence units | Workbook reconciliation; posts, comments and auxiliary captions | Eqs. 1-2 | Traceable units and decision roles |
| Topic and spatial linkage | Word- and character-level TF-IDF; guided topic matching; curated place gazetteer | Eq. 3 | Seven issue families and 42 places |
| Multilayer network | Sequential, semantic, spatial and decision edges | Eq. 4 | 2,071-node directed network |
| Tiki-taka motifs | Progressive triples and direct Problem–Solution transitions; 500 permutations | Eqs. 5, 5a | Exploratory sequence deviations |
| Future reachability | Six-step discounted maximum path to implementation/evidence sinks | Eqs. 6, 6a | Decision-Sink Potential |
| Topological diagnostics | Vietoris-Rips H0, persistence entropy and Mapper | Eqs. 7-8 | Multiscale structural diagnostics |
| Structural priority | Six topic indicators; entropy weighting | Eqs. 9-10 | Topic-level planning-attention priority |
| Evidence efficiency | D0–D3 burden, rank agreement and top-three overlap | Eqs. 11a–b | Minimum tested high-fidelity evidence package |

Table 2 (continued). Reproduced entropy weights for structural priority

| Indicator | Aggregation and interpretation | Entropy weight |
| --- | --- | --- |
| Risk signal | Share of human topic units coded problem, constraint, equity/value or impact | 0.135242 |
| Decision maturation | Share of human topic units coded solution, implementation or evidence | 0.098205 |
| Evidence density | Share of human topic units coded evidence | 0.142052 |
| Forward progression | Archived topic-level forward-progression indicator | 0.220882 |
| Sink maturity | Archived topic-level sink maturity; distinct from the mean of thread-level maxima | 0.189713 |
| Spatial breadth | Count of distinct normalized places linked to each topic | 0.213907 |

Table 2 (continued). Documented network layer construction

| Layer | Edge rule | Direction or reliability |
| --- | --- | --- |
| Sequential | Adjacent ordered units within a thread | Forward in workbook sequence; reliability 0.92, 0.80 or 0.66 by role movement |
| Semantic | Up to nine non-self neighbors in same topic; cosine $\geq 0.30$; nondecreasing role rank | Role-ordered candidate links |
| Spatial | Shared normalized places | Modeled place linkage |

| Layer | Edge rule | Direction or reliability |
| --- | --- | --- |
| Decision | Semantic progression and decision-sink links | Modeled progression rule |
| Combined | Directed modeled network; layer counts not reported | 2,071 nodes and 3,489 reported directed edges |

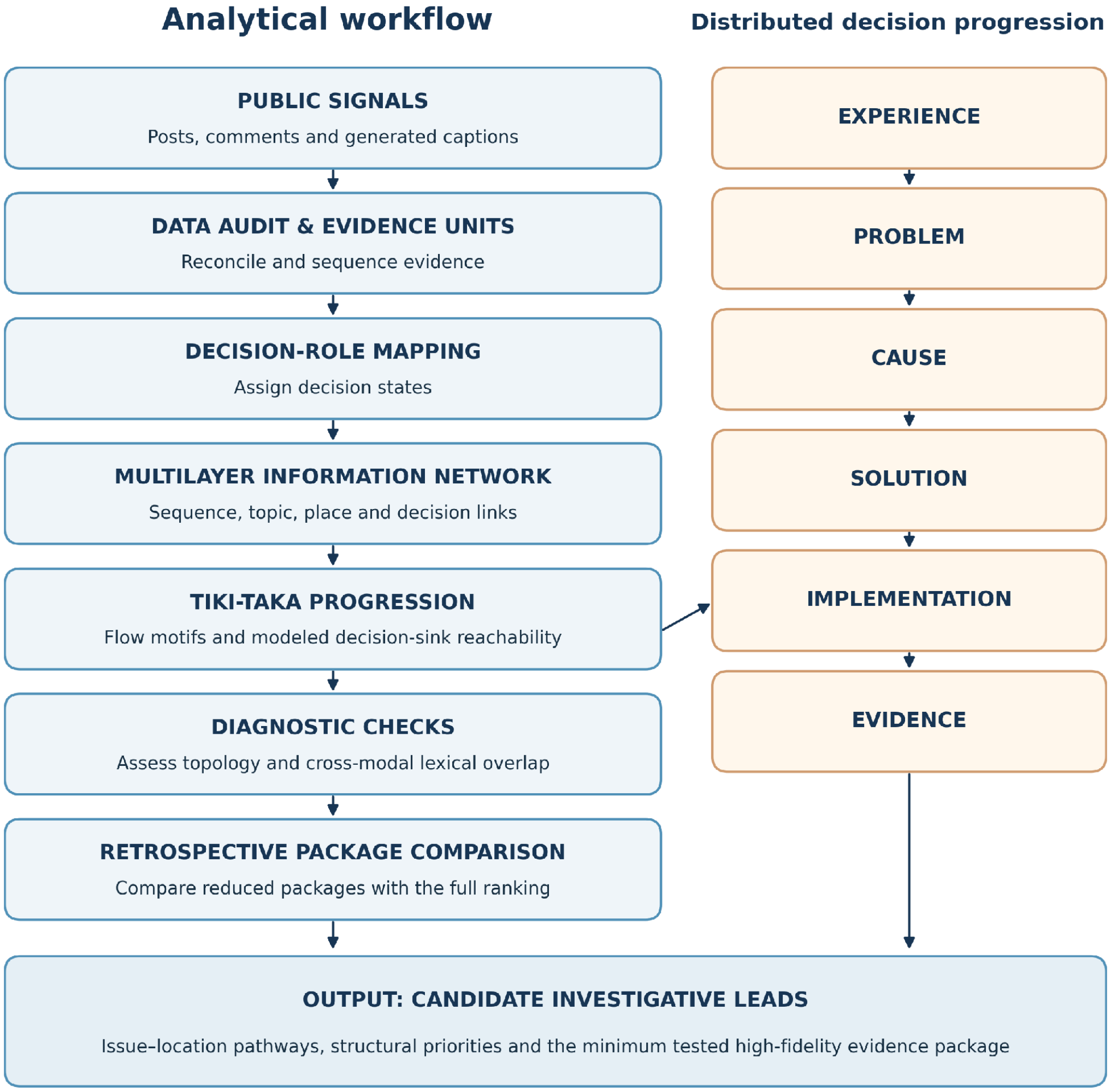

Figure 2: **TACTIC analytical workflow.**

## 3. Results and Discussion

The audit produced 2,071 units across 492 identifiable threads, as summarized in Table 1. Human content comprised 484 usable post texts and 1,227 comments, while 360 generated image captions were treated as auxiliary machine observations. The role-classification procedure assigned 233 solution units, 221 implementation units, 204 experience units, 167 problem units, 127 cause units, 53 evidence units, 49 equity/value units, 33 impact units and 21 constraint units. Another 963 units, or 46.5%, remained in the residual or other category.

The residual category comprises 605 of 1,711 human-authored units (35.4%) and 358 of 360 generated captions. Human counts by role were experience 204, problem 166, cause 127, impact 33, equity/value 49, constraint 21, solution 233, implementation 220 and evidence 53. The two nonresidual generated captions were classified as problem and implementation, one each.

The permutation analysis did not establish statistically significant overrepresentation of the tested patterns after multiplicity correction. Problem–Solution–Implementation (5 observed versus 1.374 expected; $z = 3.174$; nominal $p = 0.010$; Holm $p = 0.060$) and Cause–Solution–Implementation (4 versus 1.134; $z = 2.649$; nominal $p = 0.028$; Holm $p = 0.140$) showed positive deviations at the nominal level. These are candidate patterns for further investigation, not confirmatory evidence of collective progression.

Direct Problem–Solution transitions occurred 24 times compared with a null mean of 15.866 ($z = 2.196$, $p_{\text{nominal}} = 0.032$, $p_{\text{Holm}} = 0.140$). Because the adjusted result was not significant, these transitions are interpreted only as exploratory shortcuts or underdiagnosed remedies.

## 3.1 Network Reachability, Spatial Structure and Multimodal Evidence

Table 3 consolidates the structural, network, topological and multimodal results. The reported network contained 2,071 nodes and 3,489 directed edges. With a six-step horizon and a threshold of 0.15, 234 of 492 threads (47.6%) satisfied the modeled decision-sink reachability criterion. The mean of the thread-level maximum Decision-Sink Potential was 0.392 and the median was 0.110. This identifies paths that meet the model specification, not problems shown to be implementable.

Of the 234 threads that satisfied the modeled criterion, 169 contained an implementation or evidence unit and 65 qualified only through modeled traversal; 258 did not qualify. These counts use observed sink membership rather than inferring membership from an exact DSP score. Figure 3(b) shows concentrations near zero and one, with intermediate values also present.

Spatial linkage produced a geographically uneven footprint. Dhaka dominated place references, followed by Gazipur, Mymensingh, Chattogram, Tangail, Tongi and Savar. This pattern represents the observed discourse and platform participation rather than population risk. Nevertheless, it provides an agency-oriented filter: a high-priority topic without a stable place signal requires broader reconnaissance, whereas repeated issue–location pathways can be compared with crash, traffic, service or asset data. This interpretation is consistent with spatial-social network research showing that aggregate counts can conceal materially different spatial dynamics (Wu, Salgado, and González 2025).

Normalized H0 persistence entropy was close to its maximum across the three modality-specific point clouds, indicating relatively even distributions of the retained finite component lifetimes under the selected representation. This does not establish equivalent semantic structures or uniform pairwise distances across modalities. Mapper yielded 16 nodes, six edges and ten connected components, the largest with two nodes, under the selected lens, cover and clustering parameters. These diagnostics describe the corpus and were not direct inputs to the structural priority score.

Across the 277 eligible image threads, mean TF-IDF cosine similarity between human-authored discourse and generated image captions was 0.020, with a median of zero and a maximum of 0.204. These results indicate limited lexical overlap under the selected representation. TF-IDF similarity measures shared textual features rather than semantic equivalence; the findings do not establish that generated captions lack all decision-relevant information. Captions are treated as a distinct auxiliary evidence modality rather than substitutes for human-authored discourse.

Table 3. Consolidated Structural, Network, Topological and Multimodal Results

| Result family | Estimate | Planning interpretation |
| --- | --- | --- |
| Semantic composition | Solution 233; implementation 221; experience 204; problem 167; cause 127; evidence 53; equity/value 49; impact 33; constraint 21; other/residual 963 | 46.5% of units did not receive a specific decision role |
| Progressive motif 1 | Cause–Solution–Implementation: observed 4; null mean 1.134; $z=2.649$; nominal $p=0.028$; Holm-adjusted $p=0.140$ | Positive progressive-motif deviation; exploratory after multiplicity adjustment |
| Progressive motif 2 | Problem–Solution–Implementation: observed 5; null mean 1.374; $z=3.174$; nominal $p=0.010$; Holm-adjusted $p=0.060$ | Higher z-score and count of the two reported progressive motifs; exploratory after multiplicity adjustment |
| Direct-transition motif | Direct Problem–Solution transition: observed 24; null mean 15.866; $z=2.196$; nominal $p=0.032$; Holm-adjusted $p=0.140$ | Exploratory direct transition that may represent either an efficient shortcut or an underdiagnosed remedy |
| Network | 2,071 nodes; 3,489 directed edges; 234/492 reachable threads | 47.6% met the modeled six-step reachability criterion |
| Decision-Sink Potential | Mean thread maximum 0.392; median 0.110 | Distribution of modeled thread-level maxima |
| H0 persistence entropy | Raw: text 3.580, image 5.617, video-caption 5.151; normalized: 0.999, 0.997 and 0.999 | Near-maximal entropy of retained lifetimes, not evidence of equivalent structures |
| Mapper | 16 nodes; 6 edges; 10 components; largest component 2 | No dominant connected semantic backbone |
| Cross-modal lexical comparison | $n=277$; mean cosine 0.020; median 0; maximum 0.204 | Limited lexical overlap under TF-IDF; no test of semantic equivalence |

Table 3 (continued). Complete six-pattern permutation results, $B = 500$

| Pattern | Roles | Observed | Null mean | z | Nominal p | Holm p |
| --- | --- | --- | --- | --- | --- | --- |
| Experience–Problem–Solution | 3 | 3 | 1.402 | 1.381 | 0.152 | 0.455 |
| Problem–Cause–Solution | 3 | 0 | 0.838 | -0.905 | 1.000 | 1.000 |
| Cause–Solution–Implementation | 3 | 4 | 1.134 | 2.649 | 0.028 | 0.140 |
| Problem–Solution–Implementation | 3 | 5 | 1.374 | 3.174 | 0.010 | 0.060 |
| Solution–Implementation–Evidence | 3 | 1 | 0.472 | 0.813 | 0.391 | 0.782 |
| Direct Problem–Solution | 2 | 24 | 15.866 | 2.196 | 0.032 | 0.140 |

The matched 10,000-draw rerun preserved the null specification and all six patterns. No Holm-adjusted p-value was below 0.05 (smallest adjusted $p = 0.083$ for Problem–Solution–Implementation). The main table retains the 500-draw run for comparability.

Across the six tested patterns, no individual motif remained significant at the 0.05 familywise level after Holm adjustment. The motif findings are therefore interpreted as exploratory structural signals. Figure 3(a) visualizes the observed-to-null deviations, while Figure 3(b) presents the distribution of thread-level Decision-Sink Potential under the six-step and 0.15-threshold specification. Figure 3(a) reports standardized deviations and nominal and Holm-adjusted p-values for all six tests, distinguishing the direct two-role transition. Figure 3(b) uses 0.05-wide bins for the 492 thread-level maxima, with 1.00 included in the last bin. The dashed line marks the 0.15 threshold.

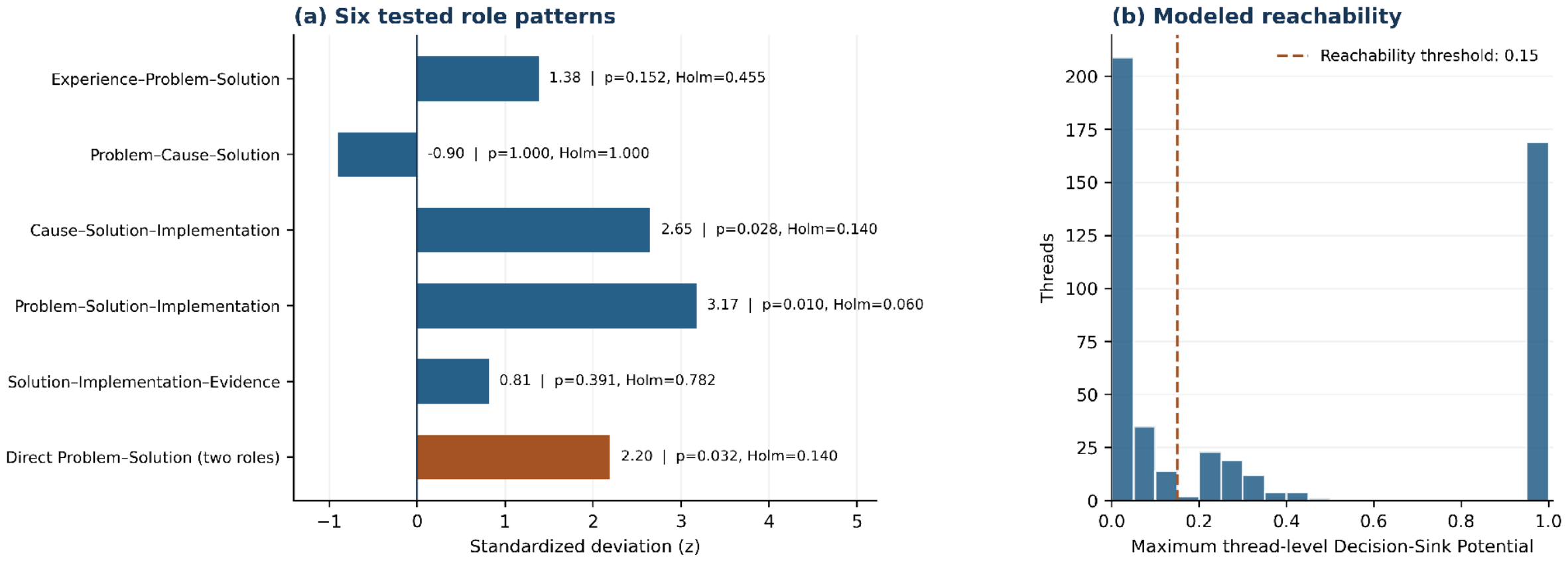

Figure 3: **Motif deviations and decision-sink reachability.**

## 3.2 Planning-Attention Priorities

Table 4 and Figure 4 compare the six-indicator structural priority with simpler descriptive baselines. Infrastructure Development, Roads and Bridges ranked first at 0.628, followed by Urban Congestion and Traffic Management at 0.579 and Rail Operations, Tracks and Incidents at 0.557. Road Safety, Enforcement and Driver Behavior ranked fourth at 0.473, followed by Metro Expansion, Fares and Service at 0.358, Bus and Passenger Service at 0.348 and Pavement Materials and Climate Resilience at 0.136. The evidence-unit-frequency baseline recovered the same three leading topics and produced high agreement with the structural ranking ($\tau=0.905$), while the thread-frequency baseline produced lower agreement ($\tau=0.524$). TACTIC therefore supplements prevalence with information about problem-to-action progression, spatial breadth, evidence density and downstream reachability.

Figure 4(a) shows the structural priority order; Figure 4(b) presents the evidence-burden and ranking-fidelity tradeoff; and Figure 4(c) compares TACTIC with the evidence-unit and thread-frequency baselines. These outputs indicate planning attention rather than project funding. Formal investment decisions would still require engineering feasibility, benefit-cost analysis, environmental review, equity assessment and institutional authority.

## 3.3 Evidence Efficiency and Evidence-Package Selection

D0 used 36.0% of modeled full-package burden, with Kendall agreement of 0.143 and recovery of one of the three leading D3 topics. D1 retained 397 first comments in the archived package count and used 53.6%, with agreement of 0.524 and recovery of two leading topics. D2 used 90.6%, recovered all three leading topics and achieved agreement of 0.905. D3 provided the full-evidence ranking. Under the predefined criteria, D2 was the minimum tested high-fidelity evidence package.

Excluding the 360 generated captions removes 126.0 of the 1,346.2 full-package burden units, or 9.36% (9.4% rounded). The reduction follows from the assumed caption weight; the empirical finding is that the complete top-three set and high rank agreement were preserved without captions. This is a lower-burden result among four tested packages, not a monetary saving or a global optimum.

The comparison is retrospective because fidelity is evaluated against the available full-evidence ranking. Prospective use would require a stopping rule that operates without that ranking, such as stability across successive batches, uncertainty bounds or independently calibrated thresholds. Avoided processing burden also differs from acquisition costs already incurred.

An assumption-based sensitivity calculation varies the caption weight from 0 to 1.00 at a comment weight of 0.60 (Table 5). The arithmetic reprices the same D2 and D3 counts; it does not rerun topic ranking or estimate agency costs. Holding the reported fidelity results fixed, D2 has lower burden than D3 at every positive caption weight and ties D3 when the caption weight is zero.

## 3.4 Comparison with Frequency Baselines

Evidence-unit frequency agreed strongly with TACTIC ($\tau = 0.905$) and reproduced the three leading topics. Thread frequency showed lower agreement ($\tau = 0.524$) and recovered two of the three. The two coefficients of 0.905 refer to different comparisons: evidence-unit frequency versus TACTIC, and D2 versus D3. In both, the single discordant pair is bus/passenger service versus metro expansion. With seven untied topics there are 21 pairs; one discordant pair gives $\tau = 19/21 \approx 0.905$. The top-three recovery measure is the number of shared topics divided by three. Metro expansion and bus/passenger service form the discordant pair between the structural and evidence-unit-frequency rankings. Agreement measures internal ranking consistency, not external decision accuracy.

Using the same six min–max normalized indicators, equal weighting gave Kendall agreement of 0.810 with the entropy-weighted ranking and retained two of its top three topics. Leave-one-indicator-out agreement ranged from 0.714 to 0.905, with two or three leading topics retained. These sensitivity checks vary ranking weights on the same archived indicators, not the underlying dataset.

Table 4. Topic Priorities, Evidence-Package Fidelity and Frequency Baselines

| Issue family | Priority score | TACTIC rank | Threads | Thread rank | Units | Unit rank | Mean sink maturity |
| --- | --- | --- | --- | --- | --- | --- | --- |
| Infrastructure development, roads and bridges | 0.628 | 1 | 117 | 1 | 494 | 1 | 0.621 |
| Urban congestion and traffic management | 0.579 | 2 | 71 | 5 | 384 | 2 | 0.538 |
| Rail operations, tracks and incidents | 0.557 | 3 | 92 | 2 | 351 | 3 | 0.567 |
| Road safety, enforcement and driver behavior | 0.473 | 4 | 73 | 4 | 257 | 4 | 0.582 |
| Metro expansion, fares and service | 0.358 | 5 | 37 | 6 | 229 | 6 | 0.685 |
| Bus/passenger service, crowding and travel | 0.348 | 6 | 74 | 3 | 249 | 5 | 0.545 |
| Pavement materials and climate resilience | 0.136 | 7 | 28 | 7 | 107 | 7 | 0.601 |

Table 4 (continued). Evidence-package comparison

| Package | Evidence included | Relative burden | Kendall $\tau$ vs. D3 | Top 3 | Burden reduction |
| --- | --- | --- | --- | --- | --- |
| D0 | Post texts (484 units) | 0.360 | 0.143 | 1/3 | 64.0% |
| D1 | Post texts + first comment (881 units) | 0.536 | 0.524 | 2/3 | 46.4% |
| D2 | All human-authored text (1,711 units) | 0.906 | 0.905 | 3/3 | 9.4% |
| D3 | D2 + generated captions (2,071 units) | 1.000 | 1.000 | 3/3 | 0.0% |

Table 4 (continued). Frequency baselines

| Baseline | Kendall τ vs. TACTIC | Top-three recovery |
| --- | --- | --- |
| Evidence-unit frequency | 0.905 | 3/3 |
| Thread frequency | 0.524 | 2/3 |

Note: Topic-level mean sink maturity and the overall mean of thread-level maximum DSP are reported in their original, separate contexts; they are not pooled or treated as interchangeable.

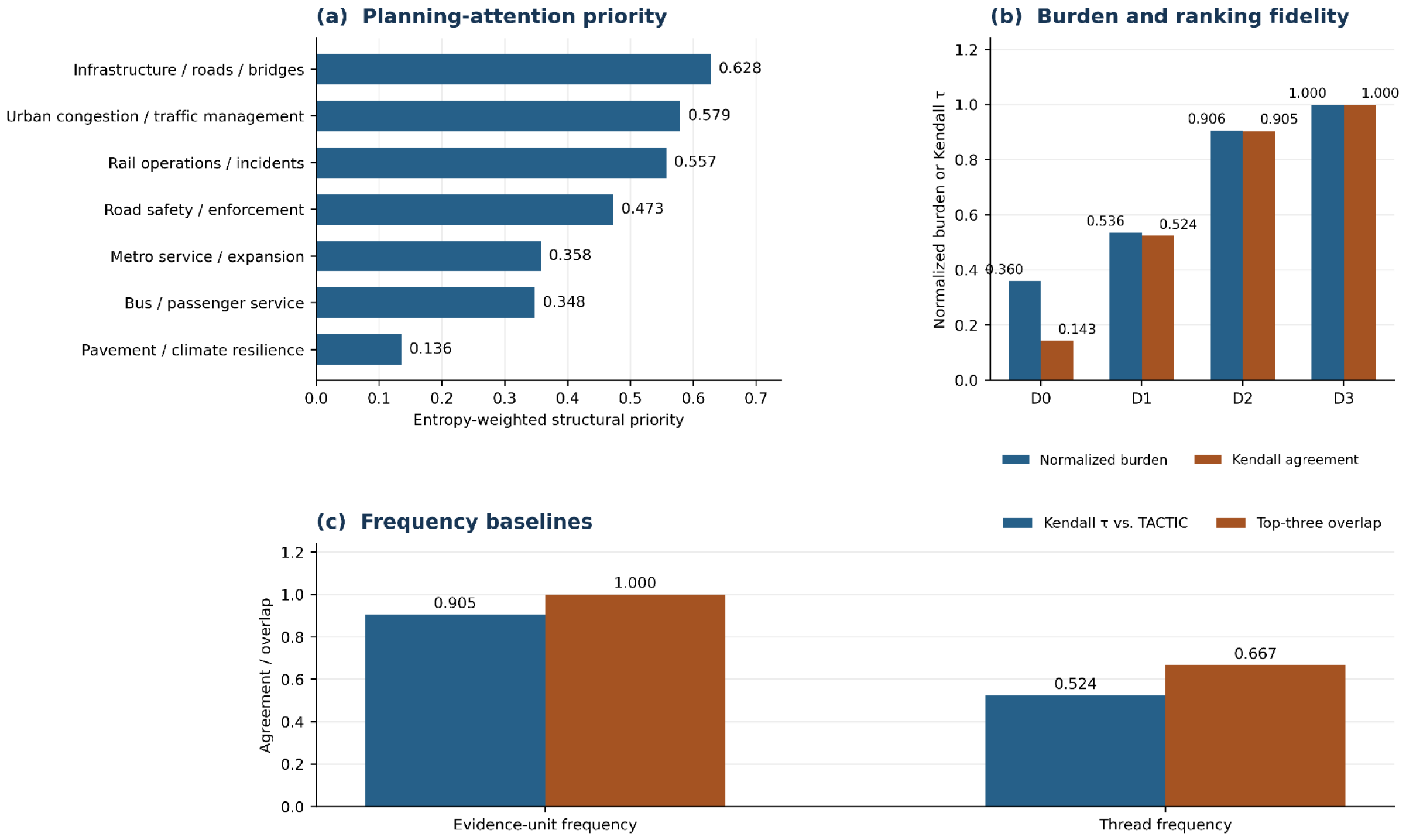

Figure 4: **Structural priorities, burden and ranking agreement.**

Table 5. Assumption-based D2–D3 burden reduction under alternative weights

| Caption weight | Comment = 0.30 | Comment = 0.60 | Comment = 0.90 | Comment = 1.00 |
| --- | --- | --- | --- | --- |
| 0.00 | 0.0% | 0.0% | 0.0% | 0.0% |
| 0.10 | 4.1% | 2.9% | 2.2% | 2.1% |
| 0.20 | 7.8% | 5.6% | 4.3% | 4.0% |
| 0.35 | 12.9% | 9.4% | 7.3% | 6.9% |
| 0.50 | 17.4% | 12.9% | 10.2% | 9.5% |
| 1.00 | 29.7% | 22.8% | 18.5% | 17.4% |

## 3.5 Implications for Transportation Agencies

Transportation agencies frequently need to determine whether a reported problem warrants further investigation before allocating resources to field surveys, consultant studies or detailed engineering assessments. TACTIC proposes an intermediate evidence-triage layer between distributed public observations and formal institutional analysis. Rather than requiring an agency to reconstruct every reported problem independently, complementary citizen contributions can provide preliminary information about its location, potential causes, operational consequences and possible remedies. These contributions can be organized into candidate investigative pathways that identify both existing information and unresolved evidence gaps.

For example, repeated reports of roadway flooding, descriptions of obstructed drainage facilities and observations of resulting service disruptions could collectively establish a more specific investigative lead than complaint frequency alone. An agency could subsequently prioritize a targeted drainage inspection, maintenance-record query or site visit rather than immediately commissioning a broader diagnostic study. Such an application would not transfer engineering responsibility to citizens. Instead, it would use distributed observations to inform the allocation of institutional verification resources.

The empirical evidence-package comparison indicates that additional information does not necessarily materially change the leading priorities. This finding motivates a selective approach to preliminary information collection. However, practical implementation would require prospective stopping criteria, independent field validation and safeguards against systematically underreported problems. Reduced duplication, better-targeted data collection and improved allocation of staff attention remain hypotheses for agency-based evaluation, not measured outcomes.

Table 6. Illustrative agency verification options (not empirically evaluated)

| Transportation concern | Citizen-generated intelligence | Targeted agency verification |
| --- | --- | --- |
| Roadway flooding | Locations and recurring drainage complaints | Drainage inspection and maintenance records |
| Pavement deterioration | Defect locations and photographs | Pavement condition assessment |
| Intersection safety | Conflict descriptions and hazardous conditions | Crash records and targeted safety study |
| Transit reliability | Delay patterns and service disruptions | AVL data and operational records |
| Traffic congestion | Reported bottlenecks | Traffic counts and signal evaluation |
| Accessibility barriers | Locations of pedestrian obstacles | Accessibility compliance assessment |

## 4. Limitations

The dataset originates from a self-selected Facebook community and does not represent the broader population of transportation users in Bangladesh. Differences in digital access, reporting behavior and platform visibility may affect which issues and locations are observed.

Participant identities and reply-to relationships were unavailable. Edges model relationships among statements, not verified interpersonal interactions or causal influence. Some connections were constructed using semantic progression rules, making modeled reachability partly dependent on the network design.

Role classification was lexicon-assisted and reviewed by one researcher. Translation uncertainty, residual assignments and the absence of independent inter-rater validation may affect the representation.

Topic coefficients, edge reliabilities, similarity thresholds, reachability horizons and decision thresholds were design parameters. Their generalizability requires independent datasets and systematic sensitivity testing. Topological diagnostics describe the corpus under the selected configuration and are not direct inputs to the priority score.

Small counts and a 500-permutation budget limit statistical precision. Motif deviations are exploratory. The absence of observed agency decisions or independent field evidence also prevents assessment of external decision accuracy. Agreement with frequency baselines or the full-evidence ranking measures internal consistency.

Burden weights were assumed relative processing values, not observed staff time or expenditure. The comparison is retrospective, because reduced packages are evaluated against the available full-evidence ranking. Prospective stopping and agency-level cost-effectiveness remain subjects for future research.

## 5. Conclusions

This study introduced TACTIC, a tiki-taka-inspired computational framework for organizing fragmented collective intelligence into decision-relevant information pathways while limiting modeled analytical burden. The framework integrates decision-role classification, multilayer network construction, semantic sequence motifs, decision-sink reachability, topological diagnostics and evidence-package comparison.

An empirical demonstration using 2,071 evidence units across 492 Road Planners Bangladesh threads identified positive deviations in selected progressive semantic sequences. None of the six tested patterns remained statistically significant after Holm adjustment. Under the specified network configuration, 234 threads (47.6%) satisfied the modeled decision-sink reachability criterion. These results characterize structural opportunities for information progression rather than causal influence or implementation feasibility.

The structural ranking exhibited substantial agreement with evidence-unit frequency and added information on semantic progression, spatial linkage and downstream reachability. Among the four tested packages, human-authored posts and comments preserved all three leading topics and maintained high agreement with the full-evidence ranking while avoiding 9.4% of modeled analytical burden.

TACTIC distinguishes observed issue prominence from modeled decision relevance and additional information requirements. Its potential practical value lies in helping agencies identify investigative leads before allocating resources to formal verification. The findings do not establish monetary savings, externally validated decision accuracy or a prospective stopping procedure.

Future research should evaluate the framework on independent datasets, alternative computational specifications and real-world agency decisions. Linking citizen-generated information to asset records, crash data, operational measurements, service requests and staff-cost information would make more direct assessment of decision accuracy and economic efficiency possible.

## DATA AND CODE AVAILABILITY

The study uses an archived discourse dataset originally developed through the Road Planners Bangladesh initiative. Participant identifiers were excluded from the analytical dataset, and the manuscript reports aggregate results. Access to underlying data is subject to applicable research ethics requirements, privacy protections and data-use permissions. Requests concerning analytical procedures, parameter specifications and available computational materials may be directed to the corresponding author.

## ACKNOWLEDGMENTS

The author acknowledges the contributors and ambassadors of the Road Planners Bangladesh initiative. OpenAI GPT-5.5 was used to assist with literature organization, code review, document formatting and language editing. The author retained responsibility for data interpretation, methodological decisions, source verification and the final manuscript.

## AUTHOR CONTRIBUTIONS

The author confirms contribution to the paper as follows: study conception and design, analysis and interpretation of results, draft manuscript preparation: M. S. Shahriar. The author reviewed the results and approved the final version of the manuscript.

## DECLARATION OF CONFLICTING INTERESTS

The author declared no potential conflicts of interest with respect to the research, authorship, and/or publication of this article.

## FUNDING

The author disclosed no financial support for the research, authorship, and/or publication of this article.

# REFERENCES

Bekkers, Joris, and Shaunak Dabadghao. 2019. "Flow Motifs in Soccer: What Can Passing Behavior Tell Us?" *Journal of Sports Analytics* 5 (4): 299–311. https://doi.org/10.3233/JSA-190290.

Bird, Julia, Yue Li, Hossain Zillur Rahman, Martin Rama, and Anthony J. Venables. 2018. Toward Great Dhaka: A New Urban Development Paradigm Eastward. Washington, DC: World Bank. https://doi.org/10.1596/978-1-4648-1238-5.

Blei, David M., Andrew Y. Ng, and Michael I. Jordan. 2003. “Latent Dirichlet Allocation.” Journal of Machine Learning Research 3: 993–1022. https://www.jmlr.org/papers/v3/blei03a.html.

Buntaine, Mark T., Patrick Hunnicutt, and Polycarp Komakech. 2021. “The Challenges of Using Citizen Reporting to Improve Public Services: A Field Experiment on Solid Waste Services in Uganda.” Journal of Public Administration Research and Theory 31 (1): 108–127. https://doi.org/10.1093/jopart/muaa026.

Cao, Shangqing, Jiaman Wu, Aparimit Kasliwal, Baoqi Chen, Giuseppe Perona, and Marta C. González. 2026. "DeepTimeGeo: Trajectory Reconstruction from Sparse Data with Transformer." *IEEE Transactions on Intelligent Transportation Systems*, 1–14. https://doi.org/10.1109/TITS.2026.3657275.

Carlsson, Gunnar. 2009. "Topology and Data." *Bulletin of the American Mathematical Society* 46 (2): 255–308. https://doi.org/10.1090/S0273-0979-09-01249-X.

Chintakunta, Harish, Thanos Gentimis, Rocío González-Díaz, María-José Jiménez, and Hamid Krim. 2015. "An Entropy-Based Persistence Barcode." *Pattern Recognition* 48 (2): 391–401. https://doi.org/10.1016/j.patcog.2014.06.023.

Edelsbrunner, Herbert, David Letscher, and Afra Zomorodian. 2002. "Topological Persistence and Simplification." *Discrete & Computational Geometry* 28: 511–533. https://doi.org/10.1007/s00454-002-2885-2.

Ester, Martin, Hans-Peter Kriegel, Jörg Sander, and Xiaowei Xu. 1996. "A Density-Based Algorithm for Discovering Clusters in Large Spatial Databases with Noise." In *Proceedings of the Second International Conference on Knowledge Discovery and Data Mining*, 226–231. https://cdn.aaai.org/KDD/1996/KDD96-037.pdf.

Fiesler, Casey, and Nicholas Proferes. 2018. "‘Participant’ Perceptions of Twitter Research Ethics." *Social Media + Society* 4 (1): 1–14. https://doi.org/10.1177/2056305118763366.

González, Marta C., César A. Hidalgo, and Albert-László Barabási. 2008. "Understanding Individual Human Mobility Patterns." *Nature* 453: 779–782. https://doi.org/10.1038/nature06958.

Grant-Muller, Susan M., Aruna Gal-Tzur, Einat Minkov, Sheizaf Nocera, Tsvi Kuflik, and Itay Shoor. 2015. "Enhancing Transport Data Collection through Social Media Sources: Methods, Challenges and Opportunities for Textual Data." *IET Intelligent Transport Systems* 9 (4): 407–417. https://doi.org/10.1049/iet-its.2013.0214.

Grimmer, Justin, and Brandon M. Stewart. 2013. "Text as Data: The Promise and Pitfalls of Automatic Content Analysis Methods for Political Texts." *Political Analysis* 21 (3): 267–297. https://doi.org/10.1093/pan/mps028.

Gyarmati, Laszlo, Haewoon Kwak, and Pablo Rodríguez. 2014. "Searching for a Unique Style in Soccer." arXiv:1409.0308. https://doi.org/10.48550/arXiv.1409.0308.

Habernal, Ivan, and Iryna Gurevych. 2017. “Argumentation Mining in User-Generated Web Discourse.” Computational Linguistics 43 (1): 125–179. https://doi.org/10.1162/coli_a_00276.

Holm, Sture. 1979. "A Simple Sequentially Rejective Multiple Test Procedure." *Scandinavian Journal of Statistics* 6 (2): 65–70. https://doi.org/10.2307/4615733.

Howard, Ronald A. 1966. “Information Value Theory.” IEEE Transactions on Systems Science and Cybernetics 2 (1): 22–26. https://doi.org/10.1109/TSSC.1966.300074.

Hwang, Ching-Lai, and Kwangsun Yoon. 1981. *Multiple Attribute Decision Making: Methods and Applications*. Berlin: Springer. https://doi.org/10.1007/978-3-642-48318-9.

Jiang, Shan, Yingxiang Yang, Siddharth Gupta, Daniele Veneziano, Shounak Athavale, and Marta C. González. 2016. "The TimeGeo Modeling Framework for Urban Motility without Travel Surveys." *Proceedings of the National Academy of Sciences* 113 (37): E5370–E5378. https://doi.org/10.1073/pnas.1524261113.

Kasliwal, Aparimit, Abdullah Alhadlaq, Ariel Salgado, Auroop R. Ganguly, and Marta C. González. 2025. "Hierarchical Analysis of Spreading Dynamics in Complex Systems." *Computer-Aided Civil and Infrastructure Engineering* 40 (31): 6223–6241. https://doi.org/10.1111/mice.70165.

Kendall, Maurice G. 1938. "A New Measure of Rank Correlation." *Biometrika* 30 (1–2): 81–93. https://doi.org/10.2307/2332226.

Kivelä, Mikko, Alex Arenas, Marc Barthelemy, James P. Gleeson, Yamir Moreno, and Mason A. Porter. 2014. "Multilayer Networks." *Journal of Complex Networks* 2 (3): 203–271. https://doi.org/10.1093/comnet/cnu016.

Liu, Zhi, Uma Bhandaram, and Nikhil Garg. 2024. “Quantifying Spatial Under-Reporting Disparities in Resident Crowdsourcing.” Nature Computational Science 4 (1): 57–65. https://doi.org/10.1038/s43588-023-00572-6.

Milo, Ron, Shai Shen-Orr, Shalev Itzkovitz, Nadav Kashtan, Dmitri Chklovskii, and Uri Alon. 2002. "Network Motifs: Simple Building Blocks of Complex Networks." *Science* 298 (5594): 824–827. https://doi.org/10.1126/science.298.5594.824.

Misra, Aditi, Aaron Gooze, Kari Watkins, Mariam Asad, and Christopher A. Le Dantec. 2014. "Crowdsourcing and Its Application to Transportation Data Collection and Management." *Transportation Research Record* 2414: 1–8. https://doi.org/10.3141/2414-01.

Olmos, Luis E., Maria Sol Tadeo, Dimitris Vlachogiannis, Fahad Alhasoun, Xavier Espinet Alegre, Catalina Ochoa, Felipe Targa, and Marta C. González. 2020. "A Data Science Framework for Planning the Growth of Bicycle Infrastructures." *Transportation Research Part C: Emerging Technologies* 115: 102640. https://doi.org/10.1016/j.trc.2020.102640.

Olteanu, Alexandra, Carlos Castillo, Fernando Diaz, and Emre Kıcıman. 2019. "Social Data: Biases, Methodological Pitfalls, and Ethical Boundaries." *Frontiers in Big Data* 2: 13. https://doi.org/10.3389/fdata.2019.00013.

Phipson, Belinda, and Gordon K. Smyth. 2010. "Permutation P-Values Should Never Be Zero: Calculating Exact P-Values When Permutations Are Randomly Drawn." *Statistical Applications in Genetics and Molecular Biology* 9 (1): Article 39. https://doi.org/10.2202/1544-6115.1585.

Rowe, Gene, and Lynn J. Frewer. 2000. "Public Participation Methods: A Framework for Evaluation." *Science, Technology, & Human Values* 25 (1): 3–29. https://doi.org/10.1177/016224390002500101.

Salton, Gerard, and Christopher Buckley. 1988. "Term-Weighting Approaches in Automatic Text Retrieval." *Information Processing & Management* 24 (5): 513–523. https://doi.org/10.1016/0306-4573(88)90021-0.

Schiff, Kaylyn Jackson. 2025. “Does Collective Citizen Input Impact Government Service Provision? Evidence from SeeClickFix Requests.” Public Administration Review 85 (1): 32–45. https://doi.org/10.1111/puar.13747.

Shahriar, Muhammad Shajid. 2026. “Compositional Co-Design of Traffic Law Reform: Integrating Citizen-Sourced Data with Strategic Game-Theoretic Analysis.” Transportation Research Record: Journal of the Transportation Research Board. https://doi.org/10.1177/03611981261473514.

Shahriar, Muhammad Shajid, Mehrabuzzaman, Soumik Nafis Sadeek, Md Asif Raihan, Moinul Hossain, and Md. Abdullah Al Mamun. 2025. "Digital Storytelling as a Transportation Planning Tool." *Transportation Research Record* 2679 (11): 373–395. https://doi.org/10.1177/03611981251347617.

Shannon, Claude E. 1948. “A Mathematical Theory of Communication.” Bell System Technical Journal 27 (3): 379–423. https://doi.org/10.1002/j.1538-7305.1948.tb01338.x.

Singh, Gurjeet, Facundo Mémoli, and Gunnar Carlsson. 2007. "Topological Methods for the Analysis of High Dimensional Data Sets and 3D Object Recognition." In *Eurographics Symposium on Point-Based Graphics*, 91–100. https://doi.org/10.2312/SPBG/SPBG07/091-100.

Slotterback, Carissa Schively. 2010. "Public Involvement in Transportation Project Planning and Design." *Journal of Architectural and Planning Research* 27 (2): 144–162.

Stab, Christian, and Iryna Gurevych. 2017. “Parsing Argumentation Structures in Persuasive Essays.” Computational Linguistics 43 (3): 619–659. https://doi.org/10.1162/coli_a_00295.

U.S. Department of Transportation. 2020. “The Kentucky Transportation Cabinet (KYTC) Discontinued Its 511 Program and Partnered with Waze to Provide Traveler Information and Save the Agency $750,000 per Year.” ITS Deployment Evaluation. Benefit ID 2020-B01436. https://www.itskrs.its.dot.gov/2020-B01436 (accessed December 15, 2026).

Walker, Joan L., Emily Ehlers, Ipsita Banerjee, and Elenna R. Dugundji. 2011. "Correcting for Endogeneity in Behavioral Choice Models with Social Influence Variables." *Transportation Research Part A: Policy and Practice* 45 (4): 362–374. https://doi.org/10.1016/j.tra.2011.01.003.

Wang, Ruiting, Jiaman Wu, Fabio Paparella, Scott J. Moura, and Marta C. González. 2026. "Sink Proximity: A Novel Approach for Online Vehicle Dispatch in Ride-Hailing." *IEEE Transactions on Intelligent Vehicles* 11 (3): 452–461. https://doi.org/10.1109/TIV.2026.3657409.

Wu, Jiaman, Ariel Salgado, and Marta C. González. 2025. "Planning the Electric Vehicle Transition by Integrating Spatial Information and Social Networks." *Nature Communications* 16: 11220. https://doi.org/10.1038/s41467-025-66072-5.

Wu, Manxi, Saurabh Amin, and Asuman E. Ozdaglar. 2021. "Value of Information in Bayesian Routing Games." *Operations Research* 69 (1): 148–163. https://doi.org/10.1287/opre.2020.1999.